\pdfoutput=1

\documentclass{article}
\usepackage{arxiv}
\usepackage[T1]{fontenc}
\usepackage{amsmath,graphicx,booktabs,array,textcomp,microtype,url}
\usepackage[hidelinks,pdftitle={TopoPix: Exhaustive Topology Enumeration of One-Capacitor AMOLED Pixel Circuits With a Diode-Connected Driving TFT},pdfauthor={Jaegang Jo}]{hyperref}
\newcolumntype{L}[1]{>{\raggedright\arraybackslash}p{#1}}
\renewcommand{\thesection}{\Roman{section}}

\renewcommand{\shorttitle}{TopoPix}
\newcommand{\starcaption}[1]{\vskip\abovecaptionskip\begin{center}\parbox{\linewidth}{\centering #1}\end{center}\vskip\belowcaptionskip}

\begin{document}

\title{TopoPix: Exhaustive Topology Enumeration of One-Capacitor AMOLED Pixel Circuits With a Diode-Connected Driving TFT}

\date{}

\author{Jaegang Jo \\ Department of Electronic Engineering, Hanyang University\\ Seoul 04763, Republic of Korea \\ \texttt{jaegang0626@gmail.com}}

\maketitle

\begin{abstract}
Pixel circuits for active-matrix organic light-emitting diode displays are usually designed by modifying a known circuit, and it is unclear how many alternatives exist. Under stated conditions, I exhaustively enumerate voltage-programmed pixel circuits with one capacitor, up to six switching transistors, and a diode-connected driving transistor. With row-by-row emission, one initialization voltage, and each switch on in only one driving phase, seven transistors are necessary if the anode is reset, and exactly six such circuits exist, including the standard seven-transistor circuit. They combine three initialization connections with two capacitor connections. An analytical proof confirms this result, and a separate search algorithm gives the same lists of circuits. Of 31 published circuits, 29 match an enumerated topology, and the other two match after one transistor is replaced by a wire. No published example was found for three of the six circuits. The six circuits were simulated with the wiring capacitance of 12 generated layouts per circuit. With single-gate switches at 60~\textdegree{}C, 60~Hz, and 100~nA, initializing the gate through the anode lowers the median current drift during a frame from 9.4\% in the standard circuit to 3.2\%. Connecting the capacitor to the supply line instead of the initialization line reduces the current change caused by a 0.1-V supply drop after programming from about 21\% to 3\%--4\%. Dual-gate switches reduce the difference in current variation and can change the ranking of the initialization connections. The lists can serve as a reference for comparing a new pixel circuit with its alternatives.
\end{abstract}

\keywords{Active-matrix organic light-emitting diode (AMOLED) \and circuit topology \and exhaustive topology enumeration \and graph theory \and pixel circuit \and thin-film transistor (TFT) \and threshold-voltage compensation}

\section{Introduction}\label{sec:I}

Active-matrix organic light-emitting diode (AMOLED) displays control the luminance of each pixel through the current supplied by a driving thin-film transistor (TFT). Because the threshold voltage of the driving TFT varies among pixels, compensation circuits have been studied since the early development of AMOLED displays \cite{dawson1998}, \cite{wei2025}. An early circuit with a diode-connected driving TFT consists of six TFTs and one capacitor (6T1C) \cite{chung2008_patent}. A 7T1C circuit, which adds a seventh TFT to reset the anode \cite{lee2018_patent}, is often used as the standard reference \cite{moon2024}--\cite{jeong2025}. Recent designs use additional transistors to reduce low-refresh-rate flicker or sensitivity to supply-voltage drop \cite{moon2026}--\cite{kim2025}. A driving method with a variable reset voltage has also been applied to an existing 8T1C circuit to reduce flicker \cite{sim2025}.

These circuits have been proposed one at a time. Several basic questions therefore remain open. It is not known whether seven transistors are necessary for the functions of the standard circuit, how many other topologies provide the same functions with the same number of devices, or whether an unexplored topology performs better. Answering these questions requires a complete list of the possible circuits under stated conditions.

Automated methods have recently been applied to pixel-circuit design. Reinforcement learning was used to construct pixel circuits that satisfy simulated performance targets \cite{cho2024}, but the search was not claimed to be complete. It was also used to reduce the layout area of a pixel circuit \cite{pyo2025}. A graph representation was used to determine the input signals of a given pixel circuit \cite{bliesener2024}. In other fields, complete sets of topologies have been generated within the device and node limits of each study for two-port circuits with one or two transconductors \cite{klumperink2001}, elementary circuits with two or three transistors \cite{shahhosseini2018}, superconducting circuits with up to five nodes \cite{weissler2026}, switched-capacitor converters \cite{zhong2022}, \cite{larsen2019}, and hybrid dc--dc converters \cite{nguyen2023}. Generative models have also been combined with graph-based checks to find new converters \cite{gao2026}. I found no prior complete enumeration of pixel circuits in the literature.

\begin{figure}[!tb]\centering\includegraphics{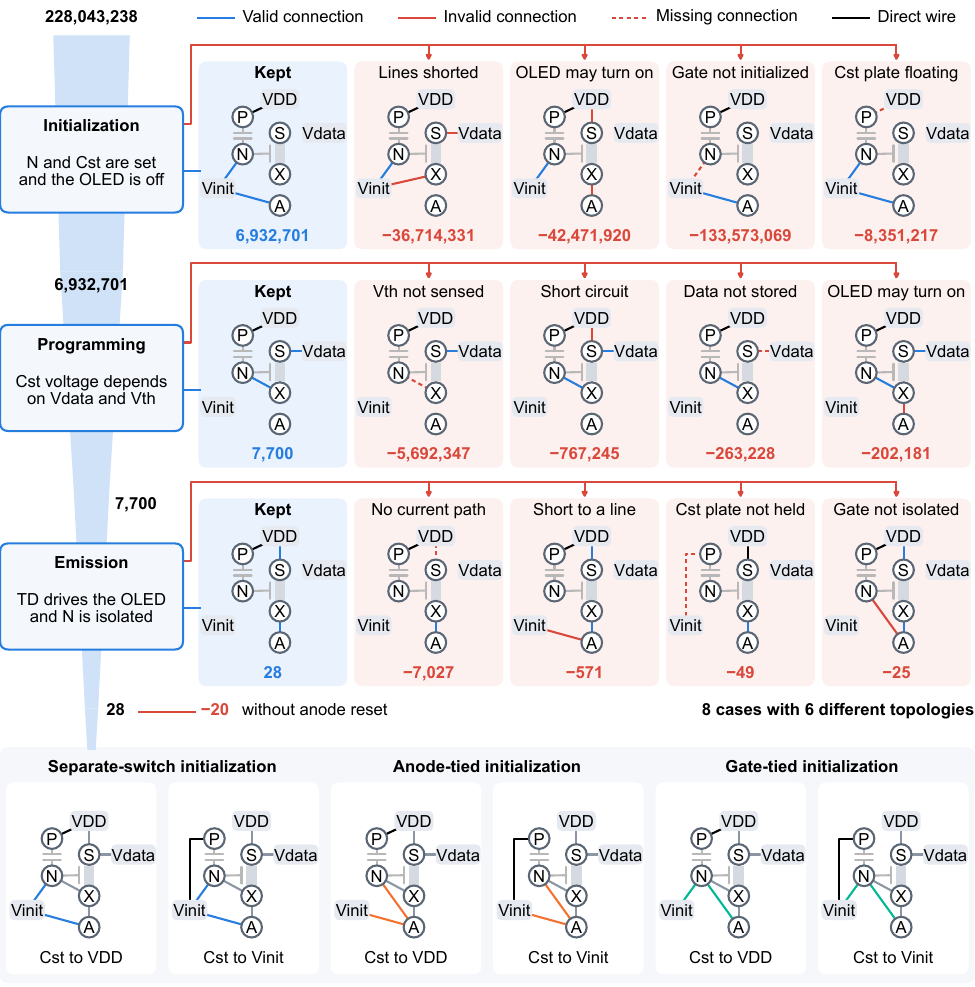}
\caption{Selection of the pixel circuits with single-phase switching. The numbers on the left give the counts of remaining cases with up to six switches. Each box shows one example of the switches that are closed in that phase. TD is the driving transistor, and N, S, and X are its gate, source, and drain, respectively. A is the anode of the organic light-emitting diode (OLED), and P is the other plate of the storage capacitor $C_{\mathrm{st}}$. Blue lines are valid connections, red lines are invalid connections, dashed red lines are missing connections, and black lines are direct wires. The numbers in the boxes give the counts of cases kept or rejected for the stated reason. A case that violates multiple rules is counted once in a fixed priority order starting with short circuits. The cases without stored data include 5,467 cases that satisfy only the programming condition of current-programmed circuits. Such circuits are outside this selection. The bottom row shows the six remaining topologies, in which the colored lines are the initialization switches and the gray lines are the programming and emission switches. The width of the blue band is proportional to the logarithm of the number of cases.}\label{fig:1}\end{figure}

Here, I enumerate all voltage-programmed one-capacitor pixel circuits that use up to six switching TFTs and compensate for the threshold voltage via a diode-connected driving TFT. I call this exhaustive enumeration method TopoPix. It covers every combination of switches, direct wires, and switching patterns allowed by the stated conditions. I prove that, with row-by-row emission and one initialization voltage, seven transistors are necessary when each switch is on in only one phase and the anode is reset, and that exactly six topologies exist. Fig.~\ref{fig:1} shows how the conditions of the three driving phases reduce about 228 million cases to these six topologies. I then compare 31 published circuits with the resulting lists. The six topologies are also simulated under the same electrical conditions, with and without wiring capacitance. When a switch may be on in two phases, 6T1C circuits can also reset the anode. The result is a complete map of the design space under the stated conditions, and it includes five topologies for which I found no published example.

\section{Circuit Model and Enumeration Conditions}\label{sec:II}

\subsection{Graph Representation}\label{sec:II-A}

A pixel circuit is represented by a graph whose vertices are electrical nodes and whose edges are switching TFTs. The circuit contains one p-type driving TFT, denoted by TD, and one storage capacitor $C_{\mathrm{st}}$. The nodes are the supply line $V_{\mathrm{DD}}$, the data line $V_{\mathrm{data}}$, the initialization line $V_{\mathrm{init}}$, the gate N, source S, and drain X of TD, the anode A of the organic light-emitting diode (OLED), and the plate P of $C_{\mathrm{st}}$, whose other plate is fixed to N. The initialization line $V_{\mathrm{init}}$ may be the same as the cathode supply line $V_{\mathrm{SS}}$. If N and A are initialized to $V_{\mathrm{init}}$ and $V_{\mathrm{SS}}$, respectively, and these voltages differ, the circuit falls under the two-initialization-voltage case in Section~\ref{sec:IV-C}. The OLED is connected between A and $V_{\mathrm{SS}}$. Each switch provides an ideal connection between two nodes during the phases in which it is on. A switch that is on in every phase is a direct wire, which merges its two nodes into one, and direct wires are therefore considered separately. A circuit with an n-type driving TFT has the same graph as a p-type circuit when all voltages, currents, and the OLED polarity are reversed.

\subsection{Connection Requirements in Each Phase}\label{sec:II-B}

During initialization, N must be connected to $V_{\mathrm{init}}$, and P must be connected to one of the voltage lines. S and X are treated as connected when checking for shorts between voltage lines because TD may be on.

During programming, N and X must be connected to each other and disconnected from S and every voltage line. When the data voltage is applied to S, P is connected to the same constant-voltage line in programming and in emission. The overdrive voltage of TD during emission is then
\begin{equation}V_{\mathrm{SG}}-|V_{\mathrm{th}}|=V_{\mathrm{DD}}-V_{\mathrm{data}}.\label{eq:1}\end{equation}
Here, $V_{\mathrm{SG}}$ and $V_{\mathrm{th}}$ are the source--gate voltage and threshold voltage of TD, respectively. When the data voltage is applied to P, S is connected to $V_{\mathrm{DD}}$ during programming, and P is connected to $V_{\mathrm{init}}$ during emission. The overdrive voltage becomes
\begin{equation}V_{\mathrm{SG}}-|V_{\mathrm{th}}|=V_{\mathrm{data}}-V_{\mathrm{init}}.\label{eq:2}\end{equation}
Both equations assume complete settling during programming and neglect the parasitic capacitance at N.

During emission, S must be connected to $V_{\mathrm{DD}}$ and X to A, while N must be isolated. X and A must be disconnected from every voltage line, P must be connected to a constant-voltage line, and the data line must be disconnected from the pixel. The OLED must be off during initialization and programming. A must therefore have no path to $V_{\mathrm{DD}}$ or $V_{\mathrm{data}}$ in either phase, including any path through TD during initialization, and it must be disconnected from S and X during programming. Two different voltage lines must never be connected to each other. Anode reset requires A to be connected to $V_{\mathrm{init}}$ during initialization or programming.

\subsection{Switch Redundancy and Drive Methods}\label{sec:II-C}

A valid circuit may contain unnecessary switches, and the count of such circuits has little meaning. Two rules are therefore applied. Rule 1 rejects a circuit when one or more of its switches can be removed. Rule 2 rejects a circuit when one of its switches can be replaced by a direct wire. In both cases, rejection applies only if the resulting circuit still satisfies the same conditions under the same drive method, and the remaining switches may then be turned on in other phases. Two drive methods are distinguished. In single-phase switching, each switch is on in exactly one phase, and three control signals are sufficient. Control signals are counted as the distinct switching patterns of the switches in a circuit. In two-phase switching, a switch may be on in up to two phases, which requires additional or overlapping control signals. Circuits with the same direct wires and switches are counted as one topology regardless of the phases in which their switches are on. The circuits for the two drive methods are counted separately because a switch that is necessary in one drive method may be redundant in the other.

\subsection{Assumptions and Scope}\label{sec:II-D}

Table~\ref{tab:I} lists the assumptions. The enumeration is complete only under these assumptions. Circuits that sense the threshold voltage with a source follower \cite{lu2006} or with a mirror transistor \cite{yoo2007} are not included. The same applies to current-programmed circuits, including those in which the OLED is connected to the source of the driving TFT \cite{he2001}, \cite{hong2004}, and to circuits that share devices with neighboring pixels.

\begin{table}[!t]\caption{Assumptions of the enumeration}\label{tab:I}\centering\footnotesize
\begin{tabular}{@{}L{\dimexpr 0.22\linewidth-1.333\tabcolsep\relax}L{\dimexpr 0.45\linewidth-1.333\tabcolsep\relax}L{\dimexpr 0.33\linewidth-1.333\tabcolsep\relax}@{}}\toprule
Item & Assumption & Reason \\ \midrule
Devices & One driving TFT, up to six switching TFTs, one capacitor & Up to the device count of the standard 7T1C circuit \\
OLED & Between the drain side of the driving TFT and $V_{\mathrm{SS}}$ & A source-side OLED needs a different compensation scheme \\
Lines & $V_{\mathrm{DD}}$, one data line, and one initialization line, which may be $V_{\mathrm{SS}}$ & Relaxed in Table~\ref{tab:III} \\
Nodes & Switches connect only $V_{\mathrm{DD}}$, $V_{\mathrm{data}}$, $V_{\mathrm{init}}$, A, N, S, X, and P, with at most one switch between any two nodes & Additional node in Section~\ref{sec:IV-C} \\
Compensation & N and X are connected during programming & Excludes source-follower and mirror circuits \\
Data input & A voltage applied to S while P is held constant, or a voltage applied to P while S is at $V_{\mathrm{DD}}$ during programming and P is at $V_{\mathrm{init}}$ during emission & Gives (1) or (2) and excludes current programming and, for data applied to S, switching P between two lines \\
Phases & Initialization, programming, and emission & Operation with more phases is not considered \\
Initialization & N is connected to $V_{\mathrm{init}}$ and P to a voltage line & A floating P preserves the voltage across $C_{\mathrm{st}}$ from the previous frame \\
OLED off state & Off during initialization and programming & Prevents unwanted emission in the black state \\
Current from $V_{\mathrm{DD}}$ to $V_{\mathrm{init}}$ & Not allowed during initialization & Relaxed in Table~\ref{tab:III} \\
Emission & Row by row, with the data line disconnected & Relaxed in Table~\ref{tab:III} \\
Neighboring pixels & No shared devices or anodes & Each pixel is considered independently \\
\bottomrule\end{tabular}\end{table}

\section{Enumeration Method}\label{sec:III}

\subsection{Phase-by-Phase Filtering}\label{sec:III-A}

The enumeration follows the general approach of earlier complete enumerations of small circuits \cite{klumperink2001}, \cite{shahhosseini2018}, in which all connections within stated limits are considered. The phase-by-phase filtering, which examines each driving phase separately and rejects unsuitable connections, was developed in this work for pixel circuits. For each set of up to six switches, the search covers every combination of the six possible switching patterns per switch. Each pattern turns a switch on in one or two of the three phases. Switches between two voltage lines are excluded in advance. The same applies to direct wires that violate the emission conditions, and 14 sets of direct wires remain. Together with these direct wires, the switches give 13,678,139,120 cases, of which 228,043,238 use single-phase switching. The enumeration covers all of these cases without generating them one by one because each phase can be examined independently. Across the 14 sets of direct wires, only 11,901 combinations of direct wires and closed switches satisfy the initialization conditions, 15 satisfy the conditions for voltage programming, and 24 satisfy the emission conditions. Combining one set of closed switches from each phase for the same direct wires, with a total of up to six different switches and a consistent connection of P, leaves 260 cases. These cases are then classified by anode reset and drive method, and the redundant circuits are removed.

Fig.~\ref{fig:1} traces the cases of single-phase switching through the three phases. The numbers were obtained with the conditions of the phase-by-phase filtering. Initialization rejects 97\% of these cases, and the most common reason is that N is not connected to $V_{\mathrm{init}}$. The other rejected cases connect two voltage lines to each other, connect the anode to a line that could turn on the OLED, or leave P floating.

Of the 6,932,701 cases that satisfy the initialization conditions, only 7,700 also satisfy the programming conditions. In 82\% of the rejected cases, the first violated rule is that N and X must be connected to sense the threshold voltage. In emission, most of the rejected cases have no current path from $V_{\mathrm{DD}}$ to the OLED, and 28 cases remain.

Twenty of these cases do not reset the anode. The other eight cases correspond to six distinct topologies because the circuits with separate-switch initialization (Section~\ref{sec:IV-B}) can reset the anode in either initialization or programming. All six topologies use exactly six switches.

\subsection{Verification by Branching Search}\label{sec:III-B}

The results of the phase-by-phase filtering were verified with a branching search, which was implemented as a separate program in this work. The filtering rejects unsuitable cases, whereas the branching search builds circuits by adding one switch at a time. It starts from each possible set of direct wires without any switches and selects a required connection that is still open. Every valid circuit must contain at least one switch that leads out of the corresponding group of connected nodes. The search therefore adds each of these switches in turn and repeats this step until all required connections are closed. Because every alternative is tried, no nonredundant circuit can be missed. Hitting-set trees are based on a similar branching principle \cite{reiter1987}. The filtering and the branching search returned identical lists, circuit by circuit, under all 12 tested combinations, which consist of the six sets of assumptions listed in the appendix and the two drive methods. This agreement confirms the enumeration results under the stated conditions. It does not test the conditions themselves because they are common to both methods. For that reason, the lists were also compared with published circuits and examined by circuit simulation.

\section{Enumeration Results}\label{sec:IV}

\subsection{Minimum Transistor Count}\label{sec:IV-A}

The result for single-phase switching can be derived analytically. When the data voltage is applied to S, none of the required connections can be a direct wire because each of them must be open in another phase. N--X and S--$V_{\mathrm{data}}$ must be open during emission, and N--$V_{\mathrm{init}}$ must be open during both programming and emission. S--$V_{\mathrm{DD}}$ and X--A must be open during programming, and A--$V_{\mathrm{init}}$ must be open during emission. The other pairs of these nodes cannot be connected by a direct wire either. In emission, N is isolated, S is at $V_{\mathrm{DD}}$, and X and A are disconnected from every voltage line. In programming, S is disconnected from X and A. Two voltage lines are never connected. All of these nodes are therefore separate before the switches are added.

A switch that is on joins at most two separate groups of nodes, and connecting $k$ separate nodes therefore requires at least $k-1$ switches, even when the path passes through another node. Two node groups that must be disconnected from each other in a phase cannot share a switch. In programming, \{N, X\} and \{S, $V_{\mathrm{data}}$\} must be disconnected from each other because N would otherwise be fixed by the data line. At least two switches are required. In emission, \{S, $V_{\mathrm{DD}}$\} and \{X, A\} must be disconnected from each other because TD would otherwise be shorted, and two more switches are required. The initialization of N and the reset of A require another two switches. If A is reset during programming, \{A, $V_{\mathrm{init}}$\} is disconnected from both groups in that phase. If A is reset during initialization, the three nodes N, A, and $V_{\mathrm{init}}$ must be connected, which requires two switches. In single-phase switching, a switch contributes to only one phase, and these numbers can be added. Six switches and TD give a minimum of seven transistors, as summarized in Table~\ref{tab:II}.

\begin{table}[!t]\caption{Minimum number of switches with single-phase switching}\label{tab:II}\centering\footnotesize
\begin{tabular}{@{}L{\dimexpr 0.25\linewidth-1.500\tabcolsep\relax}L{\dimexpr 0.43\linewidth-1.500\tabcolsep\relax}L{\dimexpr 0.16\linewidth-1.500\tabcolsep\relax}L{\dimexpr 0.16\linewidth-1.500\tabcolsep\relax}@{}}\toprule
Phase & Required connections & Switches & Choices \\ \midrule
Initialization & \{N, A, $V_{\mathrm{init}}$\} & 2 & 3 \\
Programming & \{N, X\} and \{S, $V_{\mathrm{data}}$\} & 2 & 1 \\
Emission & \{S, $V_{\mathrm{DD}}$\} and \{X, A\} & 2 & 1 \\
All phases & P wired to $V_{\mathrm{DD}}$ or $V_{\mathrm{init}}$ & 0 & 2 \\
Total &  & 6 & 6 \\
\bottomrule\end{tabular}\par\vspace{3pt}\parbox{\linewidth}{\footnotesize The data voltage is applied to S and the anode is reset. The total number of choices is the product of the rows. If A is reset during programming instead, initialization requires one switch and programming requires three, and the total remains six switches.}\end{table}

The same argument rules out data input through the capacitor with six switches. S can be connected to $V_{\mathrm{DD}}$ by a direct wire, saving one emission switch, but P cannot be connected to any voltage line by a direct wire because its voltage changes from $V_{\mathrm{data}}$ to $V_{\mathrm{init}}$, requiring one switch in programming and another in emission. No other direct wire is possible. P cannot be wired to S, which is at $V_{\mathrm{DD}}$, or to N, X, or A, which are disconnected from every voltage line in emission, and the remaining pairs are excluded as above. For the same reasons, \{N, X\} and \{P, $V_{\mathrm{data}}$\} in programming and \{X, A\} and \{P, $V_{\mathrm{init}}$\} in emission are separate groups. Including N--X and X--A, four switches are needed in these two phases. The initialization of N, the reset of A, and the connection of P to a voltage line during initialization require three more. This number is the same for both reset phases. If A is reset during initialization, N and A must be connected to $V_{\mathrm{init}}$ and P to a voltage line. Connecting these three separate nodes to voltage lines requires at least three switches because two voltage lines are never connected. If A is reset during programming, one switch is needed in that phase and two in initialization. At least seven switches are therefore necessary. An additional search with seven switches found 11 such circuits with eight transistors and none with fewer.

\subsection{7T1C Topologies}\label{sec:IV-B}

\begin{figure}[!tb]\centering\includegraphics{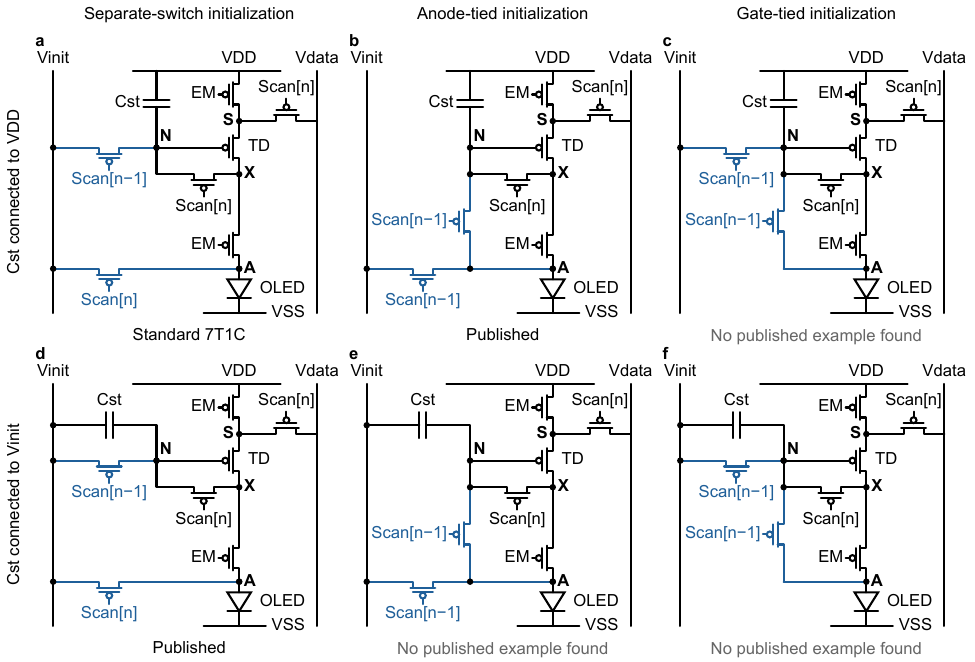}
\caption{All 7T1C topologies with anode reset when each switch is on in one phase. The columns show how the gate N and the anode A are initialized, and the rows show the connection of the storage capacitor. The blue transistors initialize N or reset A. In (a) and (d), A is shown being reset during programming, although it can also be reset during initialization. The labels at the gates give the control lines, where Scan[n$-$1] and Scan[n] are the scan lines of the previous and present rows and EM is the emission line. The switches on these lines are on during initialization, programming, and emission, respectively. The text below each circuit gives the result of the literature survey in this work.}\label{fig:2}\end{figure}

With exactly six switches, every group must be connected with the minimum number of switches. The four switches for programming and emission are then fixed. The other two switches form a tree on N, A, and $V_{\mathrm{init}}$, and three such trees exist. If A is reset during programming, the N--$V_{\mathrm{init}}$ and A--$V_{\mathrm{init}}$ switches together form one of these trees. P must be held at the same voltage in programming and emission, but no switch remains. It is therefore wired to $V_{\mathrm{DD}}$ or $V_{\mathrm{init}}$. Wiring P to any other node is excluded because S and $V_{\mathrm{data}}$ do not supply the same voltage in both phases, X and A change with the OLED voltage, and N is the other plate of $C_{\mathrm{st}}$. All of these circuits satisfy the conditions in Section~\ref{sec:II-B}. In initialization, S and X are disconnected from every voltage line, and TD cannot connect two voltage lines even when it is on. The number of circuits is $3 \times 2=6$, which agrees with the enumeration result. Fig.~\ref{fig:2} shows all of them.

The three trees correspond to three types of initialization. In separate-switch initialization, two transistors connect N and A individually to $V_{\mathrm{init}}$. In series initialization through the anode (anode-tied), two series-connected transistors are placed between N and $V_{\mathrm{init}}$, and the node between them is tied to the anode. In series initialization through the gate (gate-tied), two series-connected transistors are placed between A and $V_{\mathrm{init}}$, and the node between them is tied to the gate. The standard 7T1C circuit is the combination of separate-switch initialization and the connection of $C_{\mathrm{st}}$ to $V_{\mathrm{DD}}$. It is one of six circuits with the minimum number of transistors. Its separate-switch initialization, which it shares with the circuit in Fig.~\ref{fig:2}(d), also allows the anode to be reset during programming and N and A to be initialized to different voltages.

\subsection{Topologies Under Modified Conditions}\label{sec:IV-C}

Table~\ref{tab:III} lists the circuits with the fewest transistors when the conditions are changed. When a switch may be on in two phases, six transistors are sufficient for anode reset, and such circuits are described in several patents \cite{han2012_patent}--\cite{nam2022_patent}. Their details are given in the appendix. If anode reset is not required, six transistors are sufficient even with single-phase switching, and two circuits exist. The one with $C_{\mathrm{st}}$ connected to $V_{\mathrm{DD}}$ is the early 6T1C circuit \cite{chung2008_patent}, and adding a switch between A and $V_{\mathrm{init}}$ gives the standard 7T1C circuit.

\begin{table}[!t]\caption{Circuits with the fewest transistors under different conditions}\label{tab:III}\centering\footnotesize
\begin{tabular}{@{}L{\dimexpr 0.24\linewidth-1.600\tabcolsep\relax}L{\dimexpr 0.13\linewidth-1.600\tabcolsep\relax}L{\dimexpr 0.07\linewidth-1.600\tabcolsep\relax}L{\dimexpr 0.09\linewidth-1.600\tabcolsep\relax}L{\dimexpr 0.47\linewidth-1.600\tabcolsep\relax}@{}}\toprule
Changed condition & Switching & Type & Number & Circuits \\ \midrule
None & Single-phase & 7T1C & 6 & Separate-switch, anode-tied, or gate-tied initialization, with $C_{\mathrm{st}}$ to $V_{\mathrm{DD}}$ or $V_{\mathrm{init}}$ (Fig.~\ref{fig:2}) \\
None & Two-phase & 6T1C & 6 & One initialization transistor at A, N, or X, with $C_{\mathrm{st}}$ to $V_{\mathrm{DD}}$ or $V_{\mathrm{init}}$ \\
Anode reset not required & Single-phase & 6T1C & 2 & One initialization transistor at N, with $C_{\mathrm{st}}$ to $V_{\mathrm{DD}}$ or $V_{\mathrm{init}}$ \\
Different initialization voltages for N and A & Single-phase & 7T1C & 3 & Separate-switch initialization, with $C_{\mathrm{st}}$ to $V_{\mathrm{DD}}$ or to one of the two initialization lines \\
Different initialization voltages for N and A & Two-phase & 7T1C & 16 & Four pairs of initialization transistors, each with three connections of $C_{\mathrm{st}}$, and four circuits with data applied to the capacitor \\
Current from $V_{\mathrm{DD}}$ to $V_{\mathrm{init}}$ allowed & Two-phase & 6T1C & 12 & The six 6T1C circuits above and six with data applied to the capacitor \\
Simultaneous emission & Single-phase & 5T1C & 3 & Data line wired to P and S wired to $V_{\mathrm{DD}}$, with two switches among $V_{\mathrm{init}}$, A, and N \\
Simultaneous emission & Two-phase & 5T1C & 6 & The three 5T1C circuits above and three with one initialization transistor at A, N, or X and a switch between $V_{\mathrm{DD}}$ and S \\
Simultaneous emission and $V_{\mathrm{DD}}$-to-$V_{\mathrm{init}}$ current allowed & Two-phase & 4T1C & 3 & Data line wired to P and S wired to $V_{\mathrm{DD}}$, with one initialization transistor at A, N, or X \\
\bottomrule\end{tabular}\par\vspace{3pt}\parbox{\linewidth}{\footnotesize All circuits reset the anode except those in the third row. Each circuit also contains the N--X and X--A switches, and each circuit with data applied to S also contains the S--$V_{\mathrm{data}}$ and S--$V_{\mathrm{DD}}$ switches. For single-phase switching, allowing current from $V_{\mathrm{DD}}$ to $V_{\mathrm{init}}$ does not change the circuits of the first or seventh row. The numbers of circuits with more transistors are given in the appendix.}\end{table}

When N and A are initialized with two different voltages, they must be connected to their own voltage lines, and only separate-switch initialization remains with single-phase switching. With two-phase switching, the 6T1C circuits disappear because one initialization transistor cannot supply two voltages. Seven transistors are then necessary, and N or A can also be initialized through X.

When current from $V_{\mathrm{DD}}$ to $V_{\mathrm{init}}$ is allowed during initialization, the current flows through TD to X and from there to $V_{\mathrm{init}}$. Because A is connected to X in this phase, the OLED remains off only if the resistance of this path is sufficiently low, which the enumeration does not check. If all rows emit simultaneously after the entire panel has been programmed, the data line can hold P at a constant voltage during emission, and five or four transistors are sufficient. The panel must then remain dark while all rows are programmed, which shortens the emission time. The enumeration assumes that each pixel retains the voltage across $C_{\mathrm{st}}$ while the other rows are programmed, although the voltage of N follows the data line when P is wired to it. This interval was not simulated.

Two further changes leave the first two rows of Table~\ref{tab:III} unchanged. One allows an additional unnamed node, such as the intermediate node between two series transistors. The other allows P to be connected to $V_{\mathrm{DD}}$ instead of $V_{\mathrm{init}}$ during emission when the data voltage is applied to P, which also cancels the threshold voltage but requires a data voltage higher than $V_{\mathrm{DD}}$. Both changes add only 7T1C circuits with two-phase switching and data input through the capacitor.

\section{Comparison With Published Circuits}\label{sec:V}

Published circuits were collected from patents and papers available in December 2026. A further search targeted the 7T1C and 6T1C topologies with anode reset for which no example had been found. A circuit was included only when its connections could be confirmed in the original document. The search procedure is described in the appendix.

Circuits from 19 patents and 8 papers were expressed in the same notation and matched against the enumerated lists. After conversion, each selected circuit had to satisfy either the assumptions in Table~\ref{tab:I} or one of the relaxed sets of assumptions in Section~\ref{sec:IV-C}. Four conversions were applied to the published circuits. First, circuits with an n-type driving TFT were converted to the p-type form by exchanging the roles of the supply lines. Second, series switches driven by a common signal were counted as one switch when the node between them had no other connection. Third, each group of parallel switches between the same nodes was counted as one switch, even when their control signals differed. Fourth, the optional or additional devices noted in Table~\ref{tab:IV} were omitted. Only the connections were then compared. The types of the switching TFTs, the control lines, the timing, and any additional phases were not considered, and a match therefore does not mean that the published circuit is driven as assumed here. Of the 31 selected circuits, 29 were found in the lists. Twenty-six of them satisfy the basic assumptions, one requires $V_{\mathrm{DD}}$-to-$V_{\mathrm{init}}$ current, and two use two initialization voltages. Table~\ref{tab:IV} shows that the 31 circuits have only 12 different topologies.

\begin{table}[!t]\caption{Published circuits compared with the enumerated topologies}\label{tab:IV}\centering\footnotesize
\begin{tabular}{@{}L{\dimexpr 0.46\linewidth-1.500\tabcolsep\relax}L{\dimexpr 0.29\linewidth-1.500\tabcolsep\relax}L{\dimexpr 0.07\linewidth-1.500\tabcolsep\relax}L{\dimexpr 0.18\linewidth-1.500\tabcolsep\relax}@{}}\toprule
Topology & Location in this work & Count & Sources \\ \midrule
7T1C, separate-switch initialization, $C_{\mathrm{st}}$ to $V_{\mathrm{DD}}$ (standard) & Fig.~\ref{fig:2}(a) & 8 & \cite{lee2018_patent}--\cite{jeong2025}, \cite{kim2022}--\cite{ka2024_patent} \\
7T1C, separate-switch initialization, $C_{\mathrm{st}}$ to $V_{\mathrm{init}}$ & Fig.~\ref{fig:2}(d) & 2 & \cite{hou2022_patent}, \cite{kim2020_patent} \\
7T1C, anode-tied initialization, $C_{\mathrm{st}}$ to $V_{\mathrm{DD}}$ & Fig.~\ref{fig:2}(b) & 4 & \cite{han2012_patent}, \cite{bae2015_patent}--\cite{nie2021_patent} \\
7T1C, separate-switch initialization with two voltages & Table~\ref{tab:III}, fourth row & 1 & \cite{zhao2024_patent} \\
7T1C, N initialized through X, two voltages & Table~\ref{tab:III}, fifth row & 1 & \cite{zhao2024_patent} \\
7T1C, initialization at the intermediate node of a series pair & Reduces to Table~\ref{tab:III}, second row & 1 & \cite{park2023_patent} \\
7T1C, series TFT in the drain path & Reduces to Table~\ref{tab:III}, second row & 1 & \cite{fan2021} \\
6T1C, one initialization transistor at A, $C_{\mathrm{st}}$ to $V_{\mathrm{DD}}$ & Table~\ref{tab:III}, second row & 5 & \cite{han2012_patent}--\cite{nam2022_patent} \\
6T1C, one initialization transistor at N, $C_{\mathrm{st}}$ to $V_{\mathrm{DD}}$ & Table~\ref{tab:III}, second and third rows & 4 & \cite{chung2008_patent}, \cite{fan2022}--\cite{zhou2022_patent} \\
6T1C, one initialization transistor at X, $C_{\mathrm{st}}$ to $V_{\mathrm{DD}}$ & Table~\ref{tab:III}, second row & 1 & \cite{hu2018_patent} \\
6T1C, one initialization transistor at A, $C_{\mathrm{st}}$ to $V_{\mathrm{init}}$ & Table~\ref{tab:III}, second row & 2 & \cite{huang2023_patent}, \cite{lee2024_patent} \\
6T1C, data to the capacitor & Table~\ref{tab:III}, sixth row & 1 & \cite{ka2024_patent} \\
\bottomrule\end{tabular}\par\vspace{3pt}\parbox{\linewidth}{\footnotesize Some patents contain more than one topology. The circuits from \cite{moon2026} and \cite{jeong2025} are the conventional 7T1C circuits shown in these papers and not the proposed 8T1C circuits. Both initialization transistors are marked as optional in the circuit of \cite{luo2020}. Its N--X and X--A switches are also on during initialization. Retaining only the optional initialization transistor at A or at N gives the corresponding 6T1C topology with $C_{\mathrm{st}}$ connected to $V_{\mathrm{DD}}$. The circuit of \cite{chen2019_patent} has an eighth transistor between $V_{\mathrm{init}}$ and $V_{\mathrm{DD}}$, and the 7T1C circuit of \cite{han2012_patent} has an optional second capacitor. These two devices were omitted. The circuit of \cite{nam2022_patent} is drawn with seven transistors, two of which connect X and A in parallel. The circuit of \cite{hu2018_patent} also has seven transistors, two of which are in series between N and X. The circuits of \cite{chung2008_patent}, \cite{lee2018_patent}, \cite{kim2025_patent}, \cite{lee2023_patent}, \cite{hou2022_patent}, \cite{hu2018_patent}, and the circuit with separate-switch initialization in \cite{zhao2024_patent} were read from the patent texts rather than from the drawings. The patent \cite{chung2008_patent} and the papers \cite{fan2021}, \cite{fan2022}, and \cite{fan2023} do not describe anode reset, although their topologies allow it. The light-emitting element in \cite{lee2024_patent} is an LED, and the patent states that an OLED may be used instead. The counts in this table do not reflect how widely each circuit is used in practice.}\end{table}

The two circuits not directly listed have seven transistors and an unnamed node \cite{park2023_patent}, \cite{fan2021}. When one of the series transistors is replaced by a direct wire, both reduce to the 6T1C circuit with the initialization transistor at N and $C_{\mathrm{st}}$ connected to $V_{\mathrm{DD}}$. This result does not mean that the additional transistor is unnecessary in practice. It is not required topologically and may serve another purpose, such as reducing leakage current.

Of the six published circuits with seven transistors that were taken from papers, five are the standard circuit. The anode-tied circuit in Fig.~\ref{fig:2}(b) appears in four patents, the earliest of which was filed in 2010 \cite{han2012_patent}. I found no published example of the circuits in Fig.~\ref{fig:2}(c), (e), and (f) or of two of the six 6T1C circuits with two-phase switching. Patent literature cannot be searched exhaustively by topology, and these circuits should be regarded as absent from this survey rather than unpublished. Four of these five circuits connect $C_{\mathrm{st}}$ to $V_{\mathrm{init}}$, and Section~\ref{sec:VI} shows that this connection is unfavorable when $V_{\mathrm{DD}}$ drops after programming.

\section{Simulation and Layout Comparison}\label{sec:VI}

\subsection{Simulation Conditions}\label{sec:VI-A}

The circuits were simulated with the open-source circuit simulator ngspice \cite{vogt2026}. The supply voltages, transistor sizes, and storage capacitance of 50~fF were taken from a published 7T1C circuit \cite{moon2026}. The off-state leakage model was fitted to the leakage reported in the same paper for bias-aged transistors at 60~\textdegree{}C and room temperature and for fresh transistors at room temperature. The on-state current was described by a single expression for the subthreshold and above-threshold regions, which has the form of the interpolation in the EKV model \cite{enz1995}. The parameters of the on-state current, the OLED characteristics, and the phase durations were assumed. All transistors were p-type, and only their leakage was changed with the temperature. The data voltage of each circuit was adjusted to give the same average current. The differences among the circuits are therefore more meaningful than the absolute values. As in Fig.~\ref{fig:2}, the anode was reset during programming in the circuits with separate-switch initialization and during initialization in the other circuits. The current drift during a frame was defined as the relative change from a 0.5-ms average starting 2 ms after the beginning of emission to the average over the final 0.5 ms of the frame. The model equations, the full simulation conditions, the layout rules, and the layer thicknesses are given in the appendix.

\subsection{Layout Generation and Capacitance Extraction}\label{sec:VI-B}

The layouts of all circuits were generated by a program written for this work. It uses the open-source Python packages NumPy \cite{harris2020}, SciPy \cite{virtanen2020}, and Numba \cite{lam2015} and no existing layout tool. The cell of 27.5~\textmu{}m $\times$ 55~\textmu{}m is divided into a grid of 5 $\times$ 11 squares with a side length of 5~\textmu{}m and an empty strip of 2.5~\textmu{}m. A layout is described by the rows of the control lines and the $V_{\mathrm{init}}$ line, the columns of the $V_{\mathrm{DD}}$ and data lines, the position of the block containing the driving TFT and $C_{\mathrm{st}}$, the shape of the channel of the driving TFT, and the positions and orientations of the switches. Simulated annealing \cite{kirkpatrick1983} changes these variables at random. It always accepts a change that lowers the cost and accepts other changes with a probability that decreases as the search proceeds.

After every change that causes no overlap of the placed shapes, all nets are routed again on four layers, which are the active layer, the two gate layers (Gate 1 and Gate 2), and the source/drain (SD) metal. The router connects the terminals of each net one after another along paths with the lowest cost, which are found with the shortest-path algorithm of Dijkstra \cite{dijkstra1959}, and resolves conflicts by negotiated congestion, as in the PathFinder router for field-programmable gate arrays \cite{mcmurchie1995}. Nets may first share a position. The cost of shared positions then increases in each iteration until every position is used by only one net. The cost of a layout is the sum of the routing costs and a penalty for each remaining conflict. The routing of N has an additional cost near the control and data lines because coupling to these lines changes the stored voltage. Placement and routing are thus optimized together, as was done earlier for analog cells \cite{cohn1991}.

The same design rules, cost function, and number of steps per search were used for every circuit. The search was repeated from different random layouts, and 12 layouts without a remaining conflict were selected for each circuit by their layout cost and not by their electrical characteristics. The width, spacing, and contact enclosure of each selected layout were then checked on the drawn shapes. The transistors and connections were also extracted from the shapes and compared with the intended circuit.

The wiring capacitances were extracted by solving the Laplace equation in three dimensions with assumed layer thicknesses and with cells repeated in both directions. The equation was discretized on a three-dimensional grid \cite{seidl1988} and solved with the conjugate gradient method \cite{hestenes1952}.

\subsection{Characteristics Without Wiring Capacitance}\label{sec:VI-C}

\begin{figure}[!tb]\centering\includegraphics{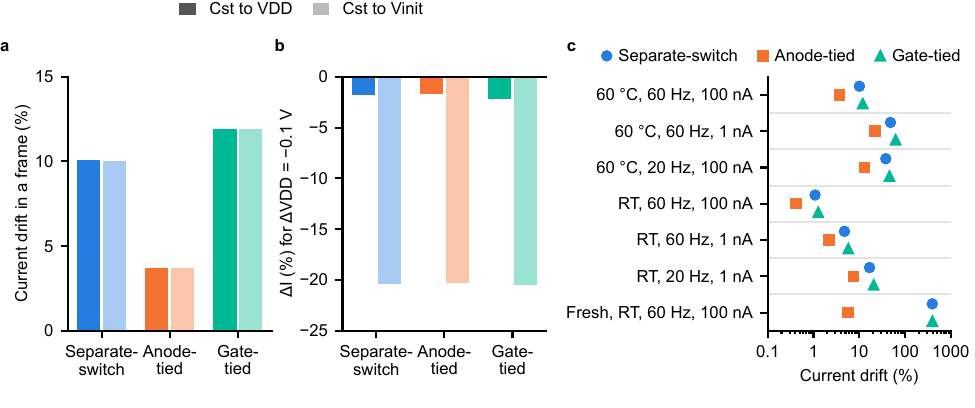}
\caption{Simulated effect of the initialization and capacitor connections. (a) OLED current drift, defined in Section~\ref{sec:VI-A}, at 60~\textdegree{}C, 60~Hz, and 100~nA. (b) Change $\Delta I$ in the current when $V_{\mathrm{DD}}$ drops by 0.1~V after programming under the same conditions. (c) Current drift of the circuits with $C_{\mathrm{st}}$ connected to $V_{\mathrm{DD}}$ under the conditions of (a) and under other conditions. The leakage currents are based on published data for bias-aged transistors at 60~\textdegree{}C and room temperature (RT) and for fresh transistors. Wiring capacitance is not included.}\label{fig:3}\end{figure}

Fig.~\ref{fig:3}(a) and (b) show that the initialization and capacitor connections of the 7T1C circuits have nearly independent effects. At 60~\textdegree{}C, 60~Hz, and 100~nA, the OLED current increased during a frame by 10.1\% with separate-switch initialization, 3.7\% with anode-tied initialization, and 11.9\% with gate-tied initialization. These values were nearly the same for both connections of $C_{\mathrm{st}}$. In contrast, a 0.1-V decrease in $V_{\mathrm{DD}}$ after programming changed the current by approximately 2\% when $C_{\mathrm{st}}$ was connected to $V_{\mathrm{DD}}$ and by approximately 20\% when it was connected to $V_{\mathrm{init}}$. N follows $V_{\mathrm{DD}}$ through $C_{\mathrm{st}}$ only in the former case. This advantage applies only to changes after programming because a lower $V_{\mathrm{DD}}$ during programming directly reduces the overdrive voltage in (1). At 60~\textdegree{}C, 60~Hz, and 100~nA, all six circuits compensated for a $\pm$0.3-V shift in the threshold voltage with a current error of at most 2.5\% when the channel charge of the switches was included.

The difference among the initialization types originates from the voltage across the off-state switches connected to N. With separate-switch initialization, approximately 5~V is applied to the switch between N and $V_{\mathrm{init}}$. The initialization switch at N in the anode-tied circuit has less than half of this voltage because it connects N to the anode instead of $V_{\mathrm{init}}$. The gate-tied circuit has one more switch at N. A lower voltage across an off-state switch was used in an 8T1C circuit to suppress flicker \cite{moon2026}, and the anode-tied circuit reduces this voltage without an additional transistor. Fig.~\ref{fig:3}(c) shows the same ranking for other temperatures, refresh rates, and current levels, although the separate-switch and gate-tied circuits are nearly equal with fresh transistors. However, the advantage of the anode-tied circuit depends on the bias level and leakage characteristics. When $V_{\mathrm{init}}$ was raised from $-$3 to $-$1~V, the current drift with separate-switch initialization decreased to 5.1\%, whereas that of the anode-tied circuit remained at 3.7\%. When the leakage current was nearly independent of the source--drain voltage, their drifts were nearly equal.

\subsection{Characteristics With Wiring Capacitance}\label{sec:VI-D}

\begin{figure}[!tb]\centering\includegraphics{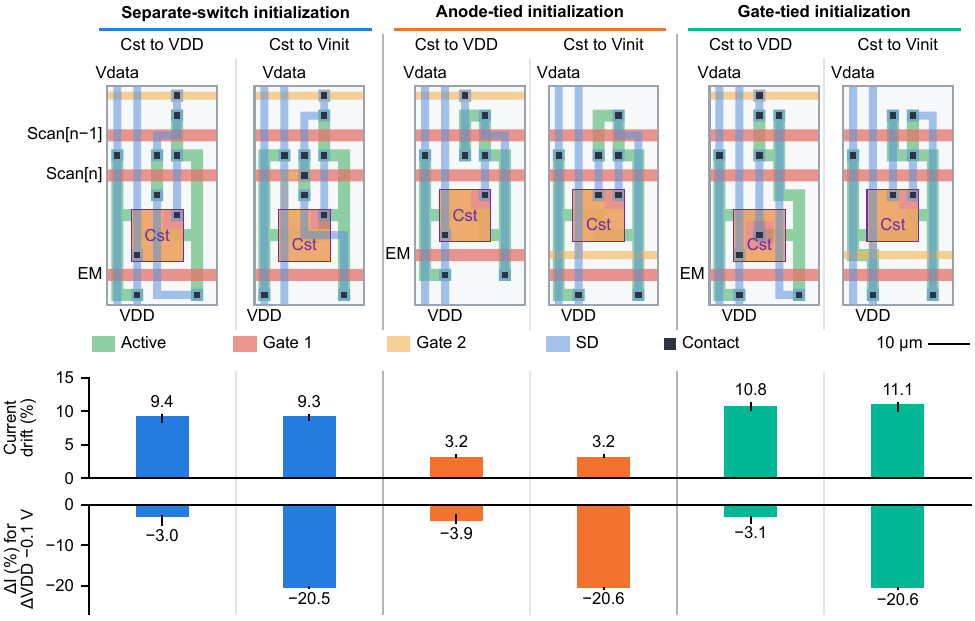}
\caption{Layouts and simulated characteristics of the six 7T1C circuits in a cell of 27.5~\textmu{}m $\times$ 55~\textmu{}m. Each column shows one circuit. Each drawing shows one of the 12 simulated layouts, selected for similar positions of the control lines. Layouts are mirrored where needed to place the data line in the left half of the cell and the control line for initialization at the top. The layers of the top-gate transistors are listed from bottom to top. Gate 1 forms the gates and control lines, and SD is the source/drain metal. Gate 2 is the second gate-metal layer, which forms the $V_{\mathrm{init}}$ line and the upper plate of $C_{\mathrm{st}}$ but no transistors. Purple boxes mark $C_{\mathrm{st}}$, which is formed where Gate 2 overlaps Gate 1 above the driving transistor. Scan[n$-$1], Scan[n], and EM are the control lines in Fig.~\ref{fig:2}. The cells repeat vertically, and their boundaries are placed to align the scan lines across the layouts. The plots show the current drift in a frame and the current change $\Delta I$ caused by a 0.1-V decrease in $V_{\mathrm{DD}}$ after programming. Bars and numbers give the medians and black vertical lines give the full ranges of 12 layouts per circuit at 60~\textdegree{}C, 60~Hz, and 100~nA.}\label{fig:4}\end{figure}

The six 7T1C circuits were compared in the cell of 27.5~\textmu{}m $\times$ 55~\textmu{}m, which corresponds to 462 pixels per inch (ppi) with two subpixels per square pixel. Fig.~\ref{fig:4} shows one layout of each circuit and the results of 12 layouts per circuit. The ranking of the initialization types by current drift is the same as without wiring. The median current drift was 9.3\%--9.4\% for separate-switch initialization, 3.2\% for anode-tied initialization, and 10.8\%--11.1\% for gate-tied initialization. The largest value among the anode-tied layouts was 3.5\%, which is below the smallest value of 8.4\% among the layouts with separate-switch initialization. The decrease in $V_{\mathrm{DD}}$ after programming changed the current by 3\%--4\% when $C_{\mathrm{st}}$ was connected to $V_{\mathrm{DD}}$ and by approximately 21\% when it was connected to $V_{\mathrm{init}}$.

\subsection{Characteristics With Dual-Gate Switches}\label{sec:VI-E}

\begin{figure}[!tb]\centering\includegraphics{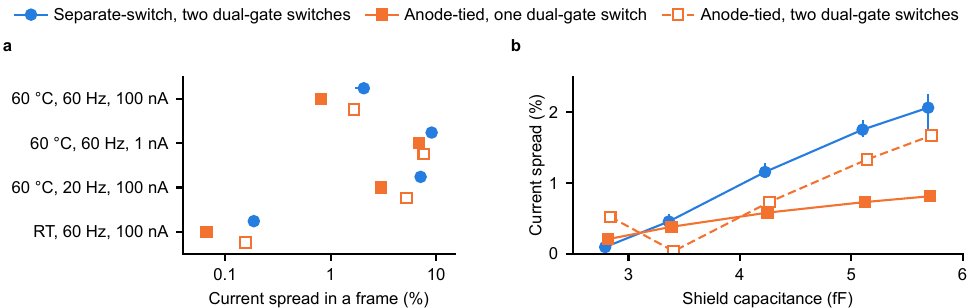}
\caption{Current spread in a frame for circuits with dual-gate switches at gate N in the cell of Fig.~\ref{fig:4}. $C_{\mathrm{st}}$ is connected to $V_{\mathrm{DD}}$. (a) Results under four conditions with the leakage of bias-aged transistors. RT denotes room temperature. (b) Dependence on the shield capacitance of the intermediate node in the dual-gate switch at 60~\textdegree{}C, 60~Hz, and 100~nA. The capacitance was varied by changing the thickness of the dielectric between the two gate layers, which also changes the other wiring capacitances. The capacitances are the extracted values, which include the screening of the gate edges by the shield. Symbols show the medians. The horizontal lines in (a) and the vertical lines in (b) show the full ranges of 12 layouts per circuit in the first row of (a) and at the largest capacitance in (b) and of 6 layouts elsewhere. The spread is defined in Section~\ref{sec:VI-E}.}\label{fig:5}\end{figure}

The switches connected to N can be implemented as planar dual-gate transistors with two channels in series to reduce leakage current. The leakage is then determined mainly by the voltage of the intermediate node between the two channels, and the advantage of the anode-tied topology becomes smaller. This node was shielded by a metal layer connected to $V_{\mathrm{DD}}$, which reduces its voltage change when the switch turns off \cite{cho2021_patent}. In Fig.~\ref{fig:5}(a), the circuit with separate-switch initialization has two dual-gate switches at N, whereas the anode-tied circuit has one or two. The anode-tied circuit with one dual-gate switch has the same configuration as in \cite{kim2023_patent}. $C_{\mathrm{st}}$ was connected to $V_{\mathrm{DD}}$ in these circuits. The current change was evaluated as the spread, which is the difference between the maximum and minimum current after the first 2 ms of emission divided by the average over the emission phase, because the sign of the drift depends on the shield capacitance. At 60~\textdegree{}C, 60~Hz, and 100~nA, the median current spread was 2.1\% for separate-switch initialization and 0.8\% and 1.7\% for the anode-tied circuit with one and two dual-gate switches, respectively. With single-gate switches, separate-switch and anode-tied initialization gave 9.3\% and 3.3\%, respectively. Under these conditions, dual-gate switches therefore reduced the difference from 6.0 to 1.3 percentage points or less.

This ranking depends on the shield capacitance of the intermediate node. As shown in Fig.~\ref{fig:5}(b), the spread of the circuit with separate-switch initialization decreases rapidly with decreasing shield capacitance because the leakage currents of its two switches at N have opposite directions and partly cancel. This principle is described in \cite{lai2023_patent}. The anode-tied circuit with one dual-gate switch had the smallest median spread down to approximately 4.2~fF, but the ranking changed at lower values. It also changed with the assumed overlap capacitance at the intermediate node and channel charge of the switches. The anode-tied circuit therefore does not always retain the current better, but its spread with one dual-gate switch remained below 0.9\% for all values in Fig.~\ref{fig:5}(b).

\section{Discussion}\label{sec:VII}

The anode-tied circuit with $C_{\mathrm{st}}$ connected to $V_{\mathrm{DD}}$ has the same numbers of transistors and control lines as the standard circuit and fits within the same cell. In the simulations, it is preferable when single-gate switches must hold the current at high temperatures or low refresh rates. This advantage requires a leakage current that increases strongly with the source--drain voltage, and it becomes smaller when $V_{\mathrm{init}}$ is raised. The standard circuit is suitable when N and A must be initialized to different voltages, as in \cite{lee2019_patent}, when the anode must be reset during programming, or when dual-gate switches or low-leakage oxide switches, as in \cite{kim2025}, already reduce the leakage sufficiently. According to a patent with the anode-tied circuit, the wire to the anode occupies space in the pixel and makes high resolution difficult \cite{bae2015_patent}. None of the three 7T1C circuits without a published example in my survey outperformed every published circuit in both current drift and response to a $V_{\mathrm{DD}}$ change.

Agreement between the filtering and the branching search does not show that the conditions themselves are correct. In an early version of this work, P was allowed to float during initialization, and both algorithms found three more 7T1C circuits with data input through the capacitor. Circuit simulation showed that the voltage from the previous frame remained on the capacitor and prevented correct programming, and the condition for P was therefore added. Completeness therefore holds only for the stated conditions, which need a separate physical check.

The enumeration treats switches as ideal and does not consider voltage ranges, settling times, or charge injection. The leakage data originate from one process, while the on-state model and layer thicknesses are assumed. Oxide switches were not simulated. Wiring resistance is not included, and no circuit was fabricated. The comparison with wiring capacitance is limited to the 7T1C circuits with one initialization voltage.

\section{Conclusion}\label{sec:VIII}

All one-capacitor AMOLED pixel circuits with a diode-connected driving TFT and up to six switches were exhaustively enumerated under stated conditions for voltage programming. With row-by-row emission, one initialization voltage, anode reset, and single-phase switching, seven transistors are necessary, and exactly six circuits exist. They are formed by three initialization connections and two capacitor connections, and the standard 7T1C circuit is one of them. The lists contain the topologies of 29 of the 31 published circuits examined, and the other two reduce to a listed circuit. No published example was found for three of the six 7T1C circuits with single-phase switching. For the six 7T1C circuits with single-gate switches under the simulated conditions, the initialization connection mainly determined the current retention during a frame, and the capacitor connection mainly determined the response to a supply-voltage change after programming. Dual-gate switches reduced the difference between separate-switch and anode-tied initialization and made it sensitive to the shield capacitance. Although the anode-tied circuit had a lower current drift with single-gate switches, the standard circuit is the usual reference design. The comparison suggests three possible reasons. The standard circuit can initialize the gate and the anode to different voltages, it can reset the anode during programming, and dual-gate switches already reduce its leakage. These reasons are inferred and not taken from reported design decisions. In addition, a published patent states that the wire to the anode makes high resolution difficult \cite{bae2015_patent}. The complete lists can serve as a reference for locating a new pixel circuit among the allowed topologies and for comparing it with the alternatives that have the same number of devices.

\section*{Code Availability}

The code, circuit lists, layouts, simulation conditions, and results are available at \url{https://github.com/jojaegang/topopix}.

\section*{Acknowledgment}

Claude (Anthropic) was used to develop the code, prepare the figures, and draft the text in all sections. Gemini (Google) was also used to draft the abstract. Codex (OpenAI) and Gemini were used for review and language editing. Claude and Gemini were also used for the literature search. This work received no external funding and was carried out with personal resources.

\clearpage\setcounter{section}{0}\renewcommand{\thesection}{S\arabic{section}}\renewcommand{\theHsection}{S\arabic{section}}

\renewcommand{\headeright}{Appendix}

\begin{center}\LARGE\textsc{Appendix: Simulation Details and 6T1C Circuits}\end{center}\phantomsection\addcontentsline{toc}{section}{Appendix: Simulation Details and 6T1C Circuits}

This appendix gives the simulation conditions and layout rules behind Figs. 3 to 5, the 6T1C circuits with two-phase switching (Section~\ref{sec:S5}), the numbers of circuits under relaxed conditions (Section~\ref{sec:S6}), and the search for published circuits (Section~\ref{sec:S7}). Section, figure, table, and equation numbers without S refer to the main text. References marked with S are listed at the end. The scripts and result files for each part are listed in the README of the code repository.

\section{Simulation Conditions}\label{sec:S1}

The six circuits in Fig.~\ref{fig:2} were simulated with ngspice [S1]. The supply voltages, transistor sizes, and storage capacitance were taken from a published 7T1C circuit [S2]. $V_{\mathrm{DD}}$ was 4.6~V, $V_{\mathrm{SS}}$ and $V_{\mathrm{init}}$ were $-$3~V, and the control signals switched between 8 and $-$7~V. The channel dimensions (width $\times$ length) were 3~\textmu{}m $\times$ 16~\textmu{}m for the driving TFT and 3~\textmu{}m $\times$ 3~\textmu{}m for the switches. $C_{\mathrm{st}}$ was 50~fF. The off-state leakage model was fitted to the leakage measured as a function of the source--drain voltage in the same paper. The data cover bias-aged transistors at 60~\textdegree{}C and room temperature and fresh transistors at room temperature. For the bias-aged transistors at a source--gate voltage of $-$5~V and source--drain voltages of 0.2--4.8~V, the maximum difference between the fit and the data extracted from the published plot was 5.2\% at 60~\textdegree{}C and 12.1\% at room temperature. The paper gives a source--gate voltage of +5~V for this measurement and $-$5~V for a similar measurement at several temperatures. I used $-$5~V because the leakage is an off-state current. At a source--drain voltage of 0.1~V, the fit at 60~\textdegree{}C was 32\%--40\% below the data measured at different gate voltages. For the fresh transistors, data were available at only three source--drain voltages (0.1, 0.5, and 5~V), and the fit differed from them by $-$52\% to +26\%. The leakage was assumed to increase exponentially with the gate voltage, and the coefficient for the bias-aged transistors at room temperature was assumed. The simulations at the two temperatures differed only in the leakage model. I assumed the on-state characteristics (with a threshold voltage of $-$2~V and a subthreshold swing of 0.25~V/decade), the OLED characteristics, and a duration of 5~\textmu{}s for each of the initialization and programming phases. The transistor current followed a square law above threshold and decreased exponentially below it. Both regions were described by (S1) and (S2) below, in which the effective gate voltage $q$ has the form of the interpolation in the EKV model [S3]. The assumed transconductance parameter (mobility times gate capacitance per area) was 2.3 \textmu{}A/V$^{2}$, the channel-length modulation parameter was 0.01~V$^{-1}$, the overlap capacitance was 1.2~fF on each side of a transistor, and the channel capacitance of the driving TFT was a constant 15~fF between its gate and source. The channel charge of the switches was neglected except in the tests of Sections S2 and S4. The OLED had a capacitance of 200~fF, a voltage of 3~V at 100~nA, and an ideality factor of 5.04. The transition time of the control signals was 0.2~\textmu{}s. Each phase began 1~\textmu{}s after the start of the transition that ended the previous phase, and the phase durations were also measured between the starts of the transitions. The emission phase lasted 1/60 or 1/20 s, and the initialization and programming phases preceded this interval. The data voltage of each circuit was adjusted between 0.1 and 5.6~V to give the same average current within 1\%. For the results in the figures, the highest values were needed at 1~nA and reached 4.70~V, which is above $V_{\mathrm{DD}}$. The differences among the circuits are therefore more meaningful than the absolute values. As in Fig.~\ref{fig:2}, the anode was reset during programming in the circuits with separate-switch initialization and during initialization in the other circuits. The current drift during a frame was defined as the relative change between two 0.5-ms averages, one starting 2 ms after the beginning of emission and the other covering the final 0.5 ms of the frame. A positive value means that the current increased.

All transistors were p-type. The on-state current from source to drain was
\renewcommand{\theHequation}{S1}\begin{equation}I_{\mathrm{on}}=\frac{k_p W}{2L}\left[q(V_{\mathrm{SG}}-|V_{\mathrm{th}}|)^2-q(V_{\mathrm{DG}}-|V_{\mathrm{th}}|)^2\right]\left(1+\lambda |V_{\mathrm{SD}}|\right),\tag{S1}\end{equation}
\renewcommand{\theHequation}{S2}\begin{equation}q(v)=a\ln\left(1+e^{v/a}\right), \quad a=\frac{2\,SS}{\ln 10},\tag{S2}\end{equation}
\noindent where $k_p$ = 2.3 \textmu{}A/V$^{2}$, $\lambda$ = 0.01~V$^{-1}$, and $SS$ = 0.25~V/decade. The off-state leakage of a switch was added to this current as
\renewcommand{\theHequation}{S3}\begin{equation}I_{\mathrm{off}}=\left[I_c\tanh\frac{V_{\mathrm{SD}}}{0.1\,\mathrm{V}}+I_l\sinh\frac{V_{\mathrm{SD}}}{V_l}\right]\exp\left[k_g\left(V_{\mathrm{off}}-5\,\mathrm{V}\right)\right],\tag{S3}\end{equation}
\noindent where $V_{\mathrm{off}}$ is the gate voltage above the higher of the source and drain voltages and is zero when this difference is negative. For numerical stability, the argument of the hyperbolic sine was limited to $\pm$14, and a resistance of 10$^{18}$ $\Omega$ was connected in parallel with each switch. The leakage of the driving TFT was neglected except for a resistance of approximately 5 $\times$ 10$^{18}$ $\Omega$. Table S1 gives the parameters for a switch of 3~\textmu{}m $\times$ 3~\textmu{}m.

\begin{table}[!htb]\starcaption{Table S1: Parameters of the off-state leakage in (S3)}\centering\footnotesize
\begin{tabular}{@{}L{\dimexpr 0.32\linewidth-1.600\tabcolsep\relax}L{\dimexpr 0.17\linewidth-1.600\tabcolsep\relax}L{\dimexpr 0.17\linewidth-1.600\tabcolsep\relax}L{\dimexpr 0.17\linewidth-1.600\tabcolsep\relax}L{\dimexpr 0.17\linewidth-1.600\tabcolsep\relax}@{}}\toprule
Transistors & $I_c$ (fA) & $I_l$ (fA) & $V_l$ (V) & $k_g$ (V$^{-1}$) \\ \midrule
Bias-aged, 60~\textdegree{}C & 1.485 & 29.56 & 2.32 & 0.09 \\
Bias-aged, room temperature & 1.070 & 1.852 & 1.86 & 0.066 \\
Fresh, room temperature & 0 & 3.96 & 0.75 & 0.58 \\
\bottomrule\end{tabular}\end{table}

The OLED was a diode with a saturation current of 10$^{-17}$ A at the default temperature of ngspice (27~\textdegree{}C). Each simulation contained a shortened frame of 1 ms with the data voltage for 100~nA, followed by the frame that was evaluated. In the tests with other device parameters, other values of $V_{\mathrm{init}}$, or channel charge, both frames had the same data voltage. The maximum time step was 100~\textmu{}s, and the ngspice tolerances were reltol = 10$^{-5}$, abstol = 10$^{-16}$ A, vntol = 10$^{-8}$ V, chgtol = 10$^{-19}$ C, and gmin = 10$^{-16}$ S. The average current was taken over the entire emission phase. ngspice calculated the averages from the time points within each interval. With a maximum time step of 2~\textmu{}s, the current drift of the six circuits at 60~\textdegree{}C, 60~Hz, and 100~nA changed by at most 0.05 percentage points. For the response to a supply-voltage change, $V_{\mathrm{DD}}$ was lowered by 0.1~V within 0.2~\textmu{}s, starting 0.5~\textmu{}s after the start of the transition that ended programming, and remained at this value until the end of the frame.

\section{Tests of the Results Without Wiring Capacitance}\label{sec:S2}

At 60~\textdegree{}C, 60~Hz, and 100~nA, all six circuits compensated for a $\pm$0.3-V shift in the threshold voltage of the driving TFT with a current error within about $\pm$1.1\%. With bias-aged transistors, the error increased at lower currents and refresh rates and reached 13\% at 1~nA and 20~Hz. With the leakage of fresh transistors, it reached 25\% at 100~nA in the circuits with a switch between N and $V_{\mathrm{init}}$. These errors do not include the channel charge that the N--X switch releases when it turns off. A channel charge corresponding to 2.6~fF in every switch was then added. It was proportional to $q(V_{\mathrm{SG}}-|V_{\mathrm{th}}|)$ and $q(V_{\mathrm{DG}}-|V_{\mathrm{th}}|)$, with half of the capacitance assigned to each side of the switch. With this charge, the error at 100~nA had the opposite sign and a magnitude of 1.9\%--2.5\%, whereas the current drift changed by less than 0.1 percentage points.

The advantage of the anode-tied circuit originates from the voltage across the switch and therefore depends on the bias level and leakage characteristics. When $V_{\mathrm{init}}$ was raised from $-$3 to $-$1~V, the current drift with separate-switch initialization decreased from 10.1\% to 5.1\%, whereas that of the anode-tied circuit remained at 3.7\%. With a 50-fA leakage current that is nearly independent of the source--drain voltage, both values were approximately 5.9\%. At 1~nA, the voltage between N and $V_{\mathrm{init}}$ is approximately 5.8~V, and the leakage is extrapolated beyond the measured range. With the leakage of fresh transistors, the circuits with a switch between N and $V_{\mathrm{init}}$ could not reach 1~nA, and Fig.~\ref{fig:3}(c) therefore compares low currents only for the bias-aged transistors.

The simulations were repeated in 58 cases with other values of the assumed parameters. In 18 cases, one parameter was set to one end of its range. In the other 40 cases, all parameters were drawn together by Latin hypercube sampling, with target currents of 10--100~nA and the leakage of bias-aged transistors at 60~\textdegree{}C or room temperature. The ranges were 1.0--3.0~V for $|V_{\mathrm{th}}|$, 1.15--4.6 \textmu{}A/V$^{2}$ for $k_p$, 0.15--0.40~V/decade for $SS$, 0--0.05~V$^{-1}$ for $\lambda$, 0.4--2.4~fF for the overlap capacitance, 5--30~fF for the channel capacitance of the driving TFT, and 50--400~fF, 2.3--3.7~V, and 3--8 for the capacitance, voltage at 100~nA, and ideality factor of the OLED. The ranking of the three initialization types was the same in all cases, and the current drift was smaller by a factor of 1.8--4.1 with anode-tied than with separate-switch initialization. The error for a threshold-voltage shift of $\pm$0.3~V depended more strongly on the assumed values and reached 5.1\% in the worst case without channel charge.

\section{Layout and Wiring Capacitance}\label{sec:S3}

The layouts were generated in a cell of 27.5~\textmu{}m $\times$ 55~\textmu{}m, which contains a grid of 5 $\times$ 11 squares with a side length of 5~\textmu{}m and an empty strip of 2.5~\textmu{}m. The minimum width and spacing were 2~\textmu{}m. The control lines and all shapes in the active layer were 3~\textmu{}m wide, the other wires were 2~\textmu{}m wide, and the contacts were squares of 2~\textmu{}m in pads of 3~\textmu{}m. Each control line is a straight horizontal line in its own grid row, and the driving TFT and $C_{\mathrm{st}}$ occupy a block of three by three grid squares that no control line crosses.

The generator is described in Section~\ref{sec:VI-B}. It combines simulated annealing [S4], shortest-path routing [S5], and negotiated congestion [S6]. Each search had 6000 steps, and each step applied one to three random changes. A placement with overlapping shapes was not routed and received a cost of 1000 plus 100 for each overlap. The temperature of the simulated annealing decreased geometrically from 60 to 0.6 in units of the cost function. The nets were routed in up to 14 iterations. The factor for present congestion started at 0.7 and increased by a factor of 1.6 in each iteration, and the history cost of a shared position increased by 0.6. Each remaining conflict added 25 to the cost. The search was run 120 times for each circuit with single-gate switches, 300 times for each anode-tied circuit with dual-gate switches, and 900 times for the circuit with separate-switch initialization and dual-gate switches, for which layouts without conflicts were found less often. The runs were divided equally among three weights (0.5, 2, and 5) for the additional routing cost of N near the control and data lines. The layouts found with each weight were ranked by cost, and 12 layouts with different extracted capacitances were taken in turn from the top of the three lists for each circuit. The first 6 of them were used for the results with 6 layouts in Fig.~\ref{fig:5}. For the drawings in Fig.~\ref{fig:4}, the layout with the smallest sum of the current changes caused by a threshold-voltage shift, a data-line step, and a $V_{\mathrm{DD}}$ step was chosen among the layouts with similar positions of the control lines.

The capacitances between the conductors were obtained by solving the Laplace equation in three dimensions, as in earlier work on wiring capacitance [S7]. The equation was discretized with finite volumes on a lateral grid of 0.5~\textmu{}m and solved with the preconditioned conjugate gradient method [S8]. The boundaries were periodic, and the conductors in neighboring cells had the same voltages as those in the simulated cell. The assumed thicknesses were 0.12~\textmu{}m for the gate insulator, as in a simulated low-temperature polycrystalline silicon (LTPS) TFT [S9], 0.15~\textmu{}m for the capacitor dielectric, 0.5~\textmu{}m for the interlayer dielectric, and 2~\textmu{}m for the planarization layer. The relative permittivities of these layers were 3.9, 7.0, 5.0, and 3.5, respectively, and that of the 3-\textmu{}m layer below the transistors was 4.0. The source/drain metal was 0.6~\textmu{}m thick, and the active and gate layers were 0.05~\textmu{}m thick in the model. A conducting plane on top of the planarization layer represented the OLED anode and was connected to A, and its capacitances to all other conductors were included. No field lines crossed the lower surface of the model. The transistor channels were excluded from the extraction because their capacitance belongs to the transistor model. The iteration ended when the preconditioned residual norm had decreased by a factor of 10$^{7}$.

The simulated $C_{\mathrm{st}}$ was kept at 50~fF in every layout to compare the circuits at the same storage capacitance. The drawn plate areas were 120, 134, or 144~\textmu{}m$^{2}$, which would give 50--60~fF with the assumed dielectric. This parallel-plate capacitance was replaced by 50~fF, and the fringing capacitance at the edges of the plates was counted as wiring capacitance. The driving TFT was also simulated with its nominal dimensions. Its bent channel had a drawn area of 54~\textmu{}m$^{2}$ instead of 48~\textmu{}m$^{2}$. The overlap capacitance was 0.8~fF on each side of a transistor, which is the value reported for a switch in [S2], instead of the 1.2~fF used without wiring. This difference has little effect on the comparison because the current drift without wiring differed by at most approximately 1 percentage point from the value at 1.2~fF when the overlap capacitance was varied from 0.4 to 2.4~fF, and the ranking remained the same. The extraction of a single switch gave 0.44~fF per gate edge on the grid of 0.5~\textmu{}m and 0.51~fF on a grid of 0.25~\textmu{}m. In the simulations with the 0.5-\textmu{}m grid, 0.43~fF was taken as included in the extracted capacitances, and only the remaining 0.37~fF was added to the transistor model. The difference of 0.01~fF from the extracted value has a negligible effect. When the extraction was repeated on a grid of 0.25~\textmu{}m for two layouts per circuit and 0.29~fF was added instead, the current drift with single-gate switches changed by less than 0.1 percentage points, and the current spread with dual-gate switches increased by up to 0.2 percentage points. The wiring added 7--16~fF to N. At 60~\textdegree{}C, 60~Hz, and 100~nA, the largest current error for a 0.3-V decrease in the magnitude of the threshold voltage was 3.9\% among all layouts with single-gate switches when the channel charge was neglected. At 1~nA, it was 10.3\%.

\section{Dual-Gate Switches}\label{sec:S4}

Each dual-gate switch consisted of two series transistors of 3~\textmu{}m $\times$ 3~\textmu{}m with a common control line. In the anode-tied circuit with one dual-gate switch, only the N--X switch has a dual gate, which is the same configuration as in [S10]. The intermediate node was shielded by an area of Gate 2 connected to $V_{\mathrm{DD}}$ [S11]. The extracted shield capacitance was approximately 5.7~fF, and it was varied in Fig.~\ref{fig:5}(b) by changing the thickness of the dielectric between the two gate layers. The spread of the circuit with separate-switch initialization decreases with decreasing shield capacitance because the voltage of N lies between the voltages of the two intermediate nodes and the leakage currents partly cancel [S12].

The ranking of the three configurations also depends on the capacitance between the intermediate node and the control line and on the channel charge, which increase the voltage step of the intermediate node when the switch turns off. The shield screens part of the field at the gate edges, and the overlap capacitance at these edges was approximately 0.6~fF instead of 0.8~fF in the simulations of Fig.~\ref{fig:5}. When it was increased to 0.8~fF, the median spreads at 5.7~fF decreased to 1.0\% for separate-switch initialization and to 0.5\% and 0.6\% for the anode-tied circuit with one and two dual-gate switches. The anode-tied circuit with one dual-gate switch then had the smallest median spread at 5.7, 3.4, and 2.8~fF but not at 5.1 and 4.2~fF. When a channel charge corresponding to 2.6~fF per transistor was added as well in three layouts per circuit, the anode-tied circuit with two dual-gate switches had the smallest median at 5.7 and 5.1~fF, and that with one dual-gate switch had the smallest median at 3.4 and 2.8~fF. At 4.2~fF, the medians of the circuit with separate-switch initialization and the anode-tied circuit with one dual-gate switch were nearly equal (0.14\% and 0.16\%). The spread of the anode-tied circuit with one dual-gate switch remained below 0.9\% in all of these cases.

\section{6T1C Circuits With Two-Phase Switching}\label{sec:S5}

In these circuits, one initialization transistor connected to A, N, or X initializes both N and A because the N--X and X--A switches are also turned on during initialization. This method is called shared-switch initialization. One of the circuits has the same connections as the early 6T1C circuit without anode reset [S13], and only the timing of its switches differs. One transistor is saved compared with single-phase switching, but four or five control signals are needed instead of three. The argument in Section~\ref{sec:IV-A} does not apply to this drive method because one switch can serve two phases, and the number of circuits therefore relies on the phase-by-phase filtering and the branching search. The survey found no published example of the circuits with the initialization transistor at N or X and $C_{\mathrm{st}}$ connected to $V_{\mathrm{init}}$. The circuit with the initialization transistor at A and $C_{\mathrm{st}}$ connected to $V_{\mathrm{init}}$ appears in two patents, the earlier of which has a priority date in 2020 [S14].

The six 6T1C circuits in Fig. S1 were simulated under the conditions of Section~\ref{sec:S1}, with single-gate switches and without wiring capacitance. The N--X switch was on during initialization and programming, the X--A switch was on during initialization and emission, and both were off in the 1-\textmu{}s intervals between the phases. Keeping the N--X switch on between initialization and programming changed the current drift by less than 0.1 percentage points at 100~nA. Table S2 shows the results with both switches off between the phases and with the five control signals in Fig. S1.

\begin{figure}[!tb]\centering\includegraphics{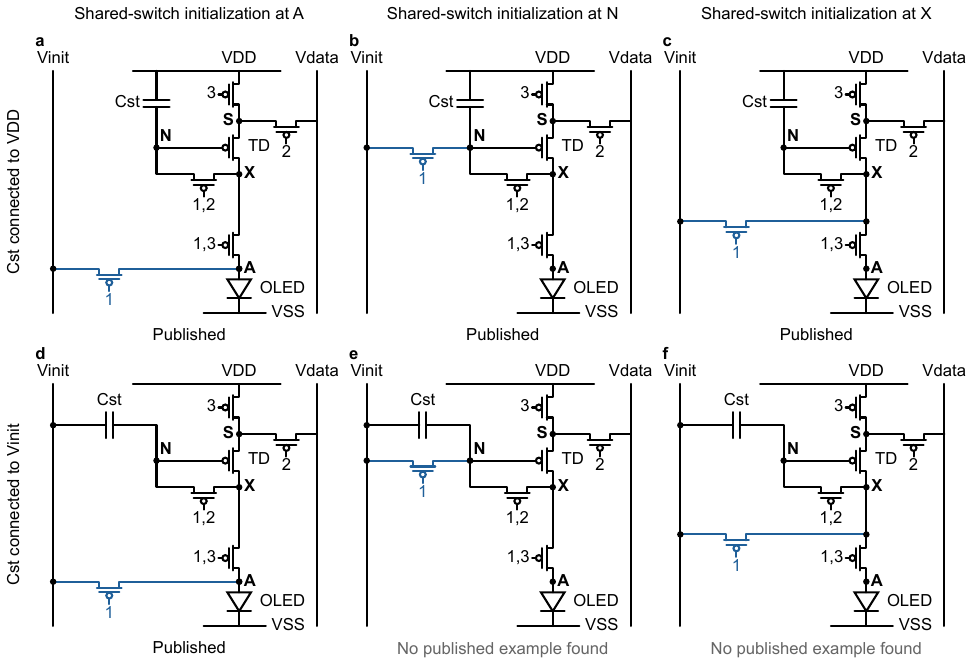}\starcaption{Figure S1: All 6T1C topologies with anode reset when a switch may be on in two phases. One initialization transistor (blue) serves both the gate N and the anode A. The numbers at the gates give the phases in which each switch is on (1, initialization; 2, programming; 3, emission). Current from $V_{\mathrm{DD}}$ to $V_{\mathrm{init}}$ during initialization is not allowed. The text below each circuit gives the result of the literature survey.}\end{figure}

\begin{table}[!htb]\starcaption{Table S2: Simulated characteristics of the 6T1C circuits at 60~\textdegree{}C, 60~Hz, and 100~nA}\centering\footnotesize
\begin{tabular}{@{}L{\dimexpr 0.17\linewidth-1.500\tabcolsep\relax}L{\dimexpr 0.43\linewidth-1.500\tabcolsep\relax}L{\dimexpr 0.2\linewidth-1.500\tabcolsep\relax}L{\dimexpr 0.2\linewidth-1.500\tabcolsep\relax}@{}}\toprule
Circuit & Initialization transistor connected to, $C_{\mathrm{st}}$ connected to & Current drift (\%) & $V_{\mathrm{DD}}$ $-$0.1~V (\%) \\ \midrule
Fig. S1(a) & A, $V_{\mathrm{DD}}$ & 1.9 & $-$1.1 \\
Fig. S1(b) & N, $V_{\mathrm{DD}}$ & 10.0 & $-$1.7 \\
Fig. S1(c) & X, $V_{\mathrm{DD}}$ & 1.9 & $-$1.1 \\
Fig. S1(d) & A, $V_{\mathrm{init}}$ & 1.9 & $-$20.2 \\
Fig. S1(e) & N, $V_{\mathrm{init}}$ & 10.1 & $-$20.4 \\
Fig. S1(f) & X, $V_{\mathrm{init}}$ & 1.9 & $-$20.2 \\
\bottomrule\end{tabular}\par\vspace{3pt}\parbox{\linewidth}{\footnotesize The last column shows the change in average current for a 0.1-V decrease in $V_{\mathrm{DD}}$ after programming.}\end{table}

When the initialization transistor was connected to A or X, the current drift was 1.9\%, which is approximately half the 3.7\% drift of the anode-tied 7T1C circuits. In these four circuits, the N--X switch is the only off-state switch connected to N, whereas the anode-tied 7T1C circuits have two such switches. When the initialization transistor was connected to N, the drift was nearly the same as with separate-switch initialization because approximately 5~V is again applied between N and $V_{\mathrm{init}}$. The response to a $V_{\mathrm{DD}}$ change again depended on the connection of $C_{\mathrm{st}}$. The smaller drift is obtained with one fewer transistor but requires additional control lines. These lines occupy area in the pixel and add coupling capacitance, which can increase the error of the threshold-voltage compensation. The values in Table S2 do not include this effect.

\section{Number of Circuits Under Relaxed Conditions}\label{sec:S6}

Table~\ref{tab:III} lists the circuits with the fewest transistors. Table S3 gives the numbers of all circuits with anode reset, including those with more transistors.

\begin{table}[!htb]\starcaption{Table S3: Number of voltage-programmed circuits with anode reset}\centering\footnotesize
\begin{tabular}{@{}L{\dimexpr 0.37\linewidth-1.714\tabcolsep\relax}L{\dimexpr 0.11\linewidth-1.714\tabcolsep\relax}L{\dimexpr 0.11\linewidth-1.714\tabcolsep\relax}L{\dimexpr 0.1\linewidth-1.714\tabcolsep\relax}L{\dimexpr 0.1\linewidth-1.714\tabcolsep\relax}L{\dimexpr 0.1\linewidth-1.714\tabcolsep\relax}L{\dimexpr 0.11\linewidth-1.714\tabcolsep\relax}@{}}\toprule
Assumption & Single-phase, 5T1C & Single-phase, 7T1C & Two-phase, 4T1C & Two-phase, 5T1C & Two-phase, 6T1C & Two-phase, 7T1C \\ \midrule
Basic assumptions (Table~\ref{tab:I}) & 0 & 6 + 0 & 0 & 0 & 6 + 0 & 6 + 14 \\
Different initialization voltages for N and A & 0 & 3 + 0 & 0 & 0 & 0 & 12 + 4 \\
Current from $V_{\mathrm{DD}}$ to $V_{\mathrm{init}}$ allowed & 0 & 6 + 0 & 0 & 0 & 6 + 6 & 6 + 0 \\
Simultaneous emission & 0 + 3 & 6 + 0 & 0 & 0 + 6 & 6 + 3 & 6 + 10 \\
Simultaneous emission and $V_{\mathrm{DD}}$-to-$V_{\mathrm{init}}$ current allowed & 0 + 3 & 6 + 0 & 0 + 3 & 0 & 6 + 6 & 6 + 0 \\
One additional unnamed node & 0 & 6 + 0 & 0 & 0 & 6 + 0 & 6 + 20 \\
\bottomrule\end{tabular}\par\vspace{3pt}\parbox{\linewidth}{\footnotesize Each nonzero entry is shown as the number of circuits with data applied to S plus the number with data applied to the capacitor. Single-phase switching has no 4T1C or 6T1C circuits.}\end{table}

The conditions in Section~\ref{sec:II-B} were changed as follows. With two initialization voltages, N must be connected to its initialization line during initialization, the last reset of A must be to the other line, and P may be connected to either line. When current from $V_{\mathrm{DD}}$ to $V_{\mathrm{init}}$ is allowed, S and X are no longer treated as connected during initialization, and only connections made by the switches themselves count as shorts. With simultaneous emission, P may also be connected to the data line during emission, which then has a constant voltage.

In Fig.~\ref{fig:1}, a rejected case is counted at the first violated rule. The order is a short between voltage lines, a connection that may turn on the OLED, gate not initialized, and floating P for initialization. For programming, it is a short between voltage lines, threshold voltage not sensed, shorted TD or $C_{\mathrm{st}}$, a connection that may turn on the OLED, and data not stored. For emission, it is a short between voltage lines, no current path, X connected to a voltage line, gate not isolated, data line connected, and P not held.

An additional unnamed node allows connections to the intermediate node between two series transistors. This node adds no circuits with data applied to S for either drive method. For single-phase switching, the reason follows from Section~\ref{sec:IV-A}. Including the additional node in a group requires one more switch, bringing the circuit total above the limit of six. New circuits appear only among the 7T1C circuits with two-phase switching and data input through the capacitor.

The threshold voltage is also canceled when the data voltage is applied to P and P is connected to $V_{\mathrm{DD}}$ instead of $V_{\mathrm{init}}$ during emission. The overdrive voltage is then $V_{\mathrm{data}}-V_{\mathrm{DD}}$, and the data voltage must be higher than $V_{\mathrm{DD}}$. This case is not included in Table~\ref{tab:I}. When it is added to the basic assumptions, the circuits with single-phase switching do not change, and the number of 7T1C circuits with two-phase switching and data input through the capacitor increases from 14 to 23. Of these 23 circuits, 20 remain when P is not allowed to be connected to the data line during initialization.

\section{Search for Published Circuits}\label{sec:S7}

The published circuits in Table~\ref{tab:IV} were collected from December 29 to 31, 2026. The first search was not exhaustive. It combined web queries, title searches in Crossref, and searches of class G09G 3/3233 of the International Patent Classification, which covers pixel circuits that control the current of the light-emitting element, with phrases describing the connections. The second search targeted the 7T1C and 6T1C topologies with anode reset for which the first search had found no example. It comprised 123 patent queries, mainly in USPTO Patent Public Search and Google Patents, and 82 literature queries, mainly in OpenAlex and by web search, in English, Chinese, Korean, and Japanese. Of the 280 patent documents and 51 papers screened in the second search, 12 papers could not be read in full. A circuit was included only when its connections could be confirmed in the original document.

\section*{Appendix References}\small\begin{list}{}{\itemsep=0pt\leftmargin=3em\labelwidth=2.6em\labelsep=.4em}

\item[{[S1]}] H. Vogt, G. Atkinson, D. Warning, and P. Nenzi, \emph{Ngspice User's Manual}, version 47, 2026. [Online]. Available: \url{https://ngspice.sourceforge.io/docs.html}

\item[{[S2]}] K. C. Moon and J.-H. Jeon, ``A 20~Hz LTPS TFT-only 8T1C AMOLED pixel circuit with over tenfold leakage current reduction by source--drain voltage control,'' \emph{Electronics}, vol. 15, no. 10, Art. no. 2226, May 2026, doi: \href{https://doi.org/10.3390/electronics15102226}{\nolinkurl{10.3390/electronics15102226}}.

\item[{[S3]}] C. C. Enz, F. Krummenacher, and E. A. Vittoz, ``An analytical MOS transistor model valid in all regions of operation and dedicated to low-voltage and low-current applications,'' \emph{Analog Integr. Circuits Signal Process.}, vol. 8, no. 1, pp. 83--114, Jul. 1995, doi: \href{https://doi.org/10.1007/BF01239381}{\nolinkurl{10.1007/BF01239381}}.

\item[{[S4]}] S. Kirkpatrick, C. D. Gelatt, and M. P. Vecchi, ``Optimization by simulated annealing,'' \emph{Science}, vol. 220, no. 4598, pp. 671--680, May 1983, doi: \href{https://doi.org/10.1126/science.220.4598.671}{\nolinkurl{10.1126/science.220.4598.671}}.

\item[{[S5]}] E. W. Dijkstra, ``A note on two problems in connexion with graphs,'' \emph{Numer. Math.}, vol. 1, no. 1, pp. 269--271, Dec. 1959, doi: \href{https://doi.org/10.1007/BF01386390}{\nolinkurl{10.1007/BF01386390}}.

\item[{[S6]}] L. McMurchie and C. Ebeling, ``PathFinder: A negotiation-based performance-driven router for FPGAs,'' in \emph{Proc. 3rd Int. ACM Symp. Field-Programmable Gate Arrays}, Feb. 1995, pp. 111--117, doi: \href{https://doi.org/10.1145/201310.201328}{\nolinkurl{10.1145/201310.201328}}.

\item[{[S7]}] A. Seidl, H. Klose, M. Svoboda, J. Oberndorfer, and W. Rosner, ``CAPCAL—A 3-D capacitance solver for support of CAD systems,'' \emph{IEEE Trans. Comput.-Aided Design Integr. Circuits Syst.}, vol. 7, no. 5, pp. 549--556, May 1988, doi: \href{https://doi.org/10.1109/43.3192}{\nolinkurl{10.1109/43.3192}}.

\item[{[S8]}] M. R. Hestenes and E. Stiefel, ``Methods of conjugate gradients for solving linear systems,'' \emph{J. Res. Nat. Bur. Standards}, vol. 49, no. 6, pp. 409--436, Dec. 1952, doi: \href{https://doi.org/10.6028/jres.049.044}{\nolinkurl{10.6028/jres.049.044}}.

\item[{[S9]}] H. I. Kim, J. M. Sung, H. U. Cho, Y. J. Kim, Y. G. Park, and W. Y. Choi, ``LTPS TFTs with an amorphous silicon buffer layer and source/drain extension,'' \emph{Electronics}, vol. 10, no. 1, Art. no. 29, Jan. 2021, doi: \href{https://doi.org/10.3390/electronics10010029}{\nolinkurl{10.3390/electronics10010029}}.

\item[{[S10]}] K. Kim, ``Pixel and display device including pixel,'' Korean Patent Appl. 10-2023-0057510 A, May 2, 2023.

\item[{[S11]}] Y. Cho, H. Kim, J.-S. Moon, S.-K. Lee, and Y. Kim, ``Pixel and organic light emitting display device including the same,'' U.S. Patent 10 943 965 B2, Mar. 9, 2021.

\item[{[S12]}] Q. Lai, Y. Zhu, J. Yang, and P. An, ``Display panel and display device,'' U.S. Patent 11 626 069 B2, Apr. 11, 2023.

\item[{[S13]}] H.-K. Chung, Y.-W. Kim, C.-Y. Oh, O.-K. Kwon, and S.-M. Choi, ``Organic light emitting device pixel circuit and driving method therefor,'' U.S. Patent 7 414 599 B2, Aug. 19, 2008.

\item[{[S14]}] Y. Huang, Y. Long, W. Huang, and B. Wang, ``Pixel driving circuit, driving method thereof and display panel,'' U.S. Patent 11 688 345 B2, Jun. 27, 2023.

\end{list}

\end{document}